\documentclass[11pt]{article}
\usepackage[T1]{fontenc}
\usepackage[utf8]{inputenc}
\usepackage{lmodern}
\usepackage[margin=2.5cm]{geometry}
\usepackage{amsmath,amssymb}
\usepackage{graphicx}
\usepackage{tikz}
\usetikzlibrary{calc}
\usepackage{booktabs}
\usepackage[authoryear,round]{natbib}
\usepackage[hidelinks]{hyperref}

\DeclareMathOperator{\sinc}{sinc}
\makeatletter
\renewcommand\paragraph{\@startsection{paragraph}{4}{\z@}%
  {3.25ex \@plus1ex \@minus.2ex}{1ex}{\normalfont\normalsize\bfseries}}
\makeatother

\title{Analytical solutions for singularities in polyhedra form factors}
\author{Byeongdu Lee\\[2pt]
  \small X-ray Science Division, Argonne National Laboratory,\\
  \small 9700 S. Cass Avenue, Lemont, IL 60439, USA\\
  \small \texttt{blee@anl.gov}}
\date{}

\hypersetup{pdftitle={Analytical solutions for singularities in polyhedra form factors},
            pdfauthor={Byeongdu Lee}}

\begin{document}

\thispagestyle{empty}
\noindent
The submitted manuscript has been created by UChicago Argonne, LLC, Operator of Argonne National Laboratory (``Argonne''). Argonne, a U.S. Department of Energy Office of Science laboratory, is operated under Contract No.\ DE-AC02-06CH11357. The U.S. Government retains for itself, and others acting on its behalf, a paid-up nonexclusive, irrevocable worldwide license in said article to reproduce, prepare derivative works, distribute copies to the public, and perform publicly and display publicly, by or on behalf of the Government. The Department of Energy will provide public access to these results of federally sponsored research in accordance with the DOE Public Access Plan. \url{http://energy.gov/downloads/doe-public-access-plan}
\newpage

\maketitle

\begin{abstract}
The form factor amplitudes of polyhedra have singularities, where the denominators of their expressions are 0. Through conventional volume integration, we derived analytical equations for the singularities of three basic polyhedra, a birectangular tetrahedron (an isosceles triangular base with its apex raised perpendicularly from the vertex between the two equal sides), triangular pyramid, and square pyramid, with which scattering from any regular and semi-regular polyhedral can be calculated.
\end{abstract}



\section{Introduction}\label{sec:intro}

Analytical form factors have been part of small-angle scattering since Rayleigh obtained the form factor amplitude of a uniform sphere \citep{rayleigh1881} and Debye expressed the intensity of an arbitrary collection of scatterers as a sum over interatomic distances \citep{debye1915}. For a body bounded by flat faces the problem is the one already solved in Fraunhofer optics for polygonal apertures, where the diffracted amplitude of a polygon collapses onto a sum of contributions from its edges and vertices \citep{komrska1982}. Carrying the same reduction into three dimensions turns the volume integral of a polyhedron into a sum over faces and then over edges, and this is the content of the divergence and Stokes' theorem construction used by modern general-purpose implementations. Closed forms for a handful of simple solids, among them the parallelepiped and the right prism, entered the small-angle literature early \citep{guinier1955,mittelbach1961} and are still the building blocks of most analysis packages \citep{li2016}. Analytical form factors have since been derived for the five Platonic solids \citep{li2011}, and the grazing-incidence literature collects the form factors of many faceted island shapes, among them pyramids and tetrahedra \citep{lazzari2002,renaud2009}.

Form factor amplitudes of arbitrary polyhedra can be obtained using the divergence and Stokes' theorem \citep{wuttke2017,pospelov2020}, or approximately from a triangulated surface \citep{chourou2013}. However, when the shape of the object is simple, an analytical equation derived from volume integration is preferable. The expression is simpler and more transparent, every term keeps a clear geometric meaning, and, as shown in this work, its value in each of the special directions where the general-case expressions (equations~\eqref{eq:7}, \eqref{eq:15} and~\eqref{eq:25}) fail can also be written in closed form. Wuttke argued for the opposite choice. Except in simple cases such as a cuboid or a prism, where direct integration gives a compact expression free of singularities \citep{wuttke2021}, expressions obtained by successive integration over the three coordinates are cumbersome, do not reflect the symmetry of the figure, and contain removable singularities that cause division by zero on the singular set and loss of precision near it; deriving numerically stable versions for a large collection of shapes would be an immense labour, and a coordinate-free treatment of arbitrary polyhedra is preferable \citep{wuttke2017,wuttke2021}. The present work answers this objection for the volume-integration route.

Nanoparticles synthesized with wet chemistry presents generally high symmetries; they are often either Platonic or Archimedean solids \citep{langille2012} and variation of those due to etching and growth at their faces and vertices \citep{oh2020,langille2012}. Previously we reported a method to derive the scattering intensities from those regular and semi-regular polyhedron \citep{senesi2015a} and their assemblies \citep{senesi2015b}. In brief, the method is based on conventional volume integration and various Fourier transform properties: addition, rotation and translation. We dissected a polyhedron of interest into a collection of a single or small numbers of basic shapes of which form factor amplitudes are known. Then, the form factor amplitude of the mother polyhedron is obtained by summing those of the daughters. The basic shapes, which we called the subunits, are typically simple polyhedrons such as hexahedron and pyramids with various shaped bases. Any pyramid can be further broken into birectangular tetrahedra (called di-rectangular tetrahedra by \citealp{senesi2015a}). Here a birectangular tetrahedron means a tetrahedron whose apex stands perpendicularly over one vertex of a triangular base, so that two of the three face angles at that vertex are right angles. \citet{wuttke2021} counts this decomposition, in which the form factor amplitude of the polyhedron is written as a sum of those of pyramids evaluated at rotated $\mathbf{q}$, among the coordinate-free treatments of arbitrary polyhedra. Croset took a different route and wrote the calculation in vector form \citep{croset2017}. Croset's vector formula is expressed only through the vertex coordinates and the way the vertices are connected, and applies to any polyhedron that can be divided into convex pieces, so no dissection into subunits is needed.

The form factor amplitudes of the basic shapes, a birectangular tetrahedron, triangular pyramid, and square pyramid, have singularities where their denominators become 0. There have been efforts to provide generic solutions for the singularities in the generic equations for polyhedra. Wuttke treated the singularities of the generic polygon and polyhedron expressions in detail \citep{wuttke2017}, and Croset found that the singularities appear when a $\mathbf{q}$ vector is perpendicular to an edge, normal to a face, or zero, and that in the first two cases the modulus $|F|$ of the form factor amplitude decays only as $q^{-2}$ and $q^{-1}$, respectively, instead of the $q^{-3}$ of a generic direction \citep{croset2017}, a link between the singularities of the particle surface and the slow decay of $|F|$ that \citet{croset2018} later extended to rounded objects with the sections method. Here $\mathbf{q}$ is normal, or perpendicular, to an edge when $\mathbf{q}\cdot\mathbf{e} = 0$, $\mathbf{e}$ being the vector along the edge. Such $\mathbf{q}$ are not a single direction: they fill a whole plane through the origin of $\mathbf{q}$ space, the plane perpendicular to the edge. For a cube with an edge along $z$, for example, every $\mathbf{q}$ in the $q_xq_y$ plane is normal to that edge. $\mathbf{q}$ is normal to a face when it is parallel to the face normal; it is then perpendicular to every edge of that face at once, so these $\mathbf{q}$ form a line through the origin, the intersection of the planes that belong to the edges of the face. The singular directions are therefore the directions in which a faceted particle scatters most strongly, and Croset accordingly calls them singularities of the scattering itself: an excess of scattering in the planes perpendicular to the edges and along the lines normal to the faces \citep{croset2017}. The latter are the scattering rods along the facet normals that are familiar from grazing-incidence scattering by faceted islands \citep{lazzari2002,renaud2009}.

The vanishing denominators themselves, however, are not physical. The form factor amplitude is the Fourier transform of the particle shape, that is, the integral of the phase factor $\exp(-j\mathbf{q}\cdot\mathbf{r})$ over the finite volume of the particle. Such an integral is finite and changes smoothly with $\mathbf{q}$ in every direction \citep{wuttke2021}, and its modulus can never exceed the particle volume $V$. Whenever a denominator in a closed-form expression vanishes, the numerator must therefore vanish at the same time, and their ratio tends to a finite value: the $0/0$ comes from the way the formula is written, not from the scattering itself. A familiar example is the sphere, $F(q) = 3V[\sin(qR) - qR\cos(qR)]/(qR)^3$, which is formally $0/0$ at $q = 0$ but tends to $V$; the function $\sinc(x) = \sin(x)/x$ used throughout this paper behaves in the same way. The finite value in a singular direction can be obtained by applying l'H\^{o}pital's rule as many times as necessary or, more simply, by returning to the integral and imposing the singular condition before integrating. We follow the second route. Setting a component of $\mathbf{q}$ to zero removes the corresponding coordinate from the phase factor, so the integral becomes simpler than the one for an arbitrary $\mathbf{q}$ that leads to the general-case expressions, and the geometric meaning of each condition stays visible. Each result was then checked against the limit of the expression from which it derives, and ultimately of the general-case expressions (section~\ref{sec:numerics}).

Because each singular condition is met only on a plane or a line in $\mathbf{q}$ space, it is tempting to assume that a calculation will practically never encounter one. In practice it does, for two reasons. First, the singular directions are not random. For a Platonic or Archimedean solid they are the high-symmetry directions of the particle, and a powder average computed on a symmetric grid of orientations, or the pattern of an oriented particle or of a superlattice of aligned particles, samples exactly these directions. \citet{wuttke2021} makes the same observation for $\mathbf{q}$ along a face normal, where round-off leaves a tiny in-plane component that produces large, symmetry-breaking errors, and traces the origin of that work to such artefacts in conventionally computed form factors. Second, the difficulty is not confined to the singular direction itself. Close to it, a general-case expression is the small difference of large, nearly equal terms, and the round-off error of the computer is amplified by a factor that grows as $1/\delta$, $\delta$ being the distance from the singular direction, or as $1/\delta^2$ when the denominator vanishes quadratically. Accuracy is therefore lost gradually over a small but finite range of directions, not at a single point. A common fix is to test whether $\mathbf{q}$ lies within a small tolerance of a singular direction and to switch to a different expression there. This removes the noise but leaves a jump in the calculated pattern, unless the expression used inside the tolerance is the correct limiting form. Wuttke's divergence-theorem algorithm avoids part of the problem by writing the form factor amplitude of each face with the sinc function, which stays finite when its argument vanishes and so removes the singularities belonging to individual edges. Where cancellation remains, for $\mathbf{q}$ nearly normal to a face and for small $q$, the algorithm switches to power series when $qr$ or $q_\parallel r$ falls below an empirically chosen value of about $10^{-2}$, $r$ being the circumradius of the polyhedron or of the face and $q_\parallel$ the component of $\mathbf{q}$ in the plane of the face \citep{wuttke2017,wuttke2021}. The limiting expressions derived here are the leading terms of such series.

In this work, we show how to derive equations for the singularities in conventional volume integration, and present analytical solutions for all possible singularities of the form factor amplitudes of three basic subunits. Because every regular and semi-regular polyhedron can be dissected into these subunits \citep{senesi2015a}, three sets of limits suffice, and the labour that a catalogue of individual shapes would require is avoided. Section~\ref{sec:approach} outlines the approach. Section~\ref{sec:origin} explains where the singularities come from and shows that the list of singular conditions is complete, and section~\ref{sec:numerics} tests every expression numerically and discusses how to evaluate them accurately. The expressions themselves are given in appendices~\ref{app:A} to~\ref{app:C}.

\section{Approach}\label{sec:approach}

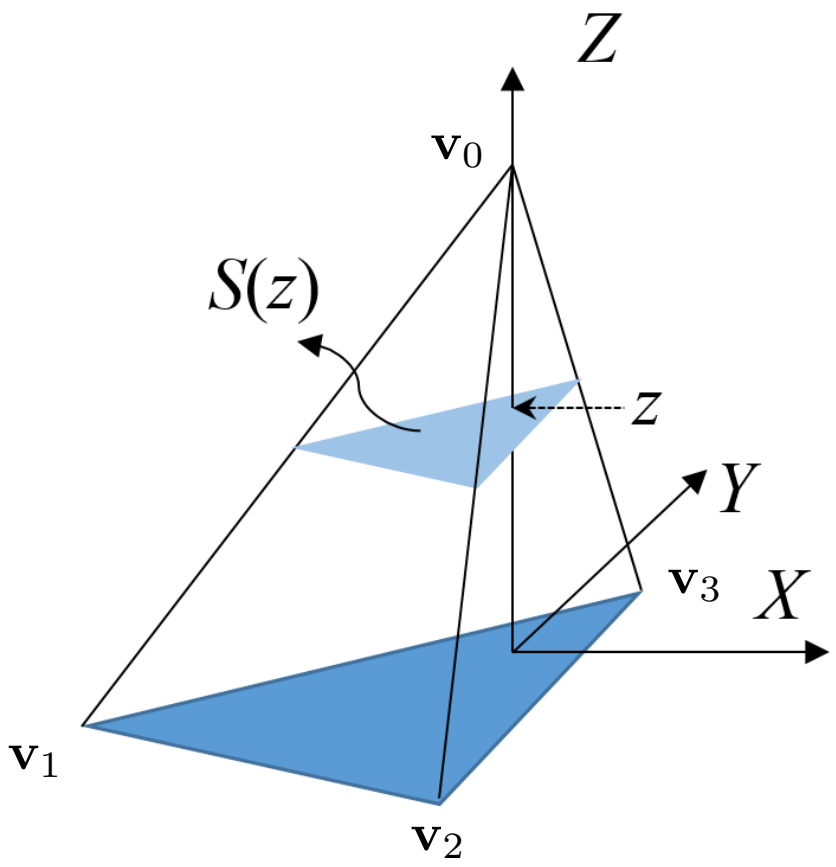
\begin{figure}[htbp]
\centering
\begin{tikzpicture}
  \node[anchor=south west,inner sep=0] (img) at (0,0) {\includegraphics[width=5.5cm]{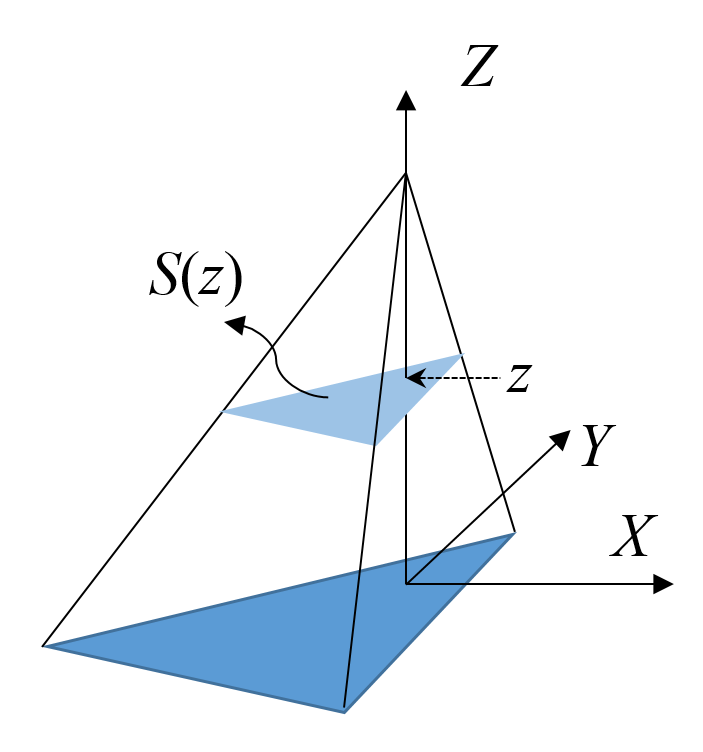}};
  \begin{scope}[x={(img.south east)},y={(img.north west)}]
    \node[left] at (0.570,0.785) {\small$\mathbf{v}_0$};
    \node[below left] at (0.063,0.141) {\small$\mathbf{v}_1$};
    \node[below] at (0.488,0.050) {\small$\mathbf{v}_2$};
    \node[right] at (0.738,0.298) {\small$\mathbf{v}_3$};
  \end{scope}
\end{tikzpicture}
\caption{An arbitrary tetrahedron with vertices $\mathbf{v}_0$ to $\mathbf{v}_3$. The homothetic centre, the apex $\mathbf{v}_0$, is on the $Z$ axis, and the slice $S(z)$ at height $z$ is parallel to the base $\mathbf{v}_1\mathbf{v}_2\mathbf{v}_3$.}\label{fig:1}
\end{figure}

The form factor amplitude of a particle of volume $V$ is

\begin{equation}
F=\int_{V} e^{-j\mathbf{q}\cdot\mathbf{r}}\,d\mathbf{r}
\label{eq:1}
\end{equation}
where the integral runs over the particle. $F$ is complex, with modulus $|F|$ and phase $\arg F$; it equals $V$ at $\mathbf{q}=0$, and the scattered intensity is proportional to $|F|^2$ (the scattering contrast is omitted throughout).

For each of the three basic shapes, it is possible to define a homothetic transformation such that a vertex of the shape is a homothetic center and the transformation axis is Z. Then the volume integral is obtained by integrating the area of the transforming plane $S$, which is a function of z, over z as below:

\begin{equation}
F=\int_{0}^{H} S(z){e}^{-j{q}_{z}z}\,dz
\label{eq:2}
\end{equation}
where

\begin{equation}
S(z)=\int_{A} {e}^{-j({q}_{x}x+{q}_{y}y)}\,dx\,dy
\label{eq:3}
\end{equation}

$S(z)$ may have singularities, where its denominator is 0. The solutions of singularities can be obtained by performing the integration with the conditions causing the singularities. For example, when ${q}_{x}=0$ is a singularity, in equation~\eqref{eq:3}, $S(z)$ at ${q}_{x}=0$ becomes

\begin{equation}
S{\left(z \right)}_{{q}_{x}=0}=\int_{A} {e}^{-j{q}_{y}y}\,dx\,dy
\label{eq:4}
\end{equation}

If this equation has also singularities, equations for the particular conditions can be derived as the same way described above. The same practice will be applied to $F$ as well.

\section{Origin of the singularities}\label{sec:origin}

The singular conditions listed in appendices~\ref{app:A} to~\ref{app:C} were collected case by case, by inspecting the denominators that appear during the integration. This leaves two questions open: whether the list is complete, and whether each limit really has to be derived separately. Both can be answered by writing the form factor amplitude of a tetrahedron as a sum of contributions from its four vertices.

Let the vertices of a tetrahedron be at positions $\mathbf{v}_0$ to $\mathbf{v}_3$, and let $\alpha_i$ be the phase of the wave scattered from vertex $i$,
\begin{equation}
\alpha_i = -\mathbf{q}\cdot\mathbf{v}_i .
\label{eq:phase}
\end{equation}
The form factor amplitude of the tetrahedron is most easily found by building the body up one dimension at a time, with the same slicing as in section~\ref{sec:approach} (figure~\ref{fig:1}); \citet{croset2017} obtained it in this way by integrating triangular slices parallel to the base. Start with a thin rod, a straight segment of length $\ell$ from $\mathbf{v}_0$ to $\mathbf{v}_1$. A point on the rod is $\mathbf{r} = \mathbf{v}_0 + t(\mathbf{v}_1-\mathbf{v}_0)$, with $t$ running from 0 at $\mathbf{v}_0$ to 1 at $\mathbf{v}_1$, and its phase $-\mathbf{q}\cdot\mathbf{r} = \alpha_0 + (\alpha_1-\alpha_0)t$ changes linearly between the values at the two ends, so that
\begin{equation}
F_{\mathrm{rod}} = \ell\int_0^1 e^{j[\alpha_0 + (\alpha_1-\alpha_0)t]}\,dt
= \ell\left[\frac{e^{j\alpha_0}}{j(\alpha_0-\alpha_1)} + \frac{e^{j\alpha_1}}{j(\alpha_1-\alpha_0)}\right]:
\label{eq:rod}
\end{equation}
the phase factor of each end, divided by its phase difference to the other end. A triangle of area $S$ with vertices $\mathbf{v}_0$, $\mathbf{v}_1$, $\mathbf{v}_2$ can be filled with rods parallel to the edge $\mathbf{v}_1\mathbf{v}_2$. Integrating equation~\eqref{eq:rod} across the triangle, each exponential again produces a difference of two exponentials divided by a phase difference, and collecting the terms gives
\begin{equation}
F_{\mathrm{tri}} = 2S\sum_{i=0}^{2}\frac{e^{j\alpha_i}}{\prod_{k\neq i} j(\alpha_i-\alpha_k)} .
\label{eq:tri}
\end{equation}
Filling the tetrahedron with triangles parallel to the face $\mathbf{v}_1\mathbf{v}_2\mathbf{v}_3$ and integrating once more gives, in the same way, $F$ as a sum over its four vertices,
\begin{equation}
F(\mathbf{q}) = 6V\sum_{i=0}^{3}\frac{e^{j\alpha_i}}{\prod_{k\neq i} j(\alpha_i-\alpha_k)}
= \frac{6V}{j^3}\sum_{i=0}^{3}\frac{e^{j\alpha_i}}{\prod_{k\neq i}\left(\alpha_i-\alpha_k\right)},
\label{eq:vertexsum}
\end{equation}
where $V$ is the volume of the tetrahedron. Each added dimension adds one vertex to the sum and one phase difference to each denominator, and the prefactors $\ell$, $2S$ and $6V$ make $F_{\mathrm{rod}}$, $F_{\mathrm{tri}}$ and $F$ equal to the length, the area and the volume at $\mathbf{q} = 0$, as they must.

Each vertex contributes its phase factor $\exp(j\alpha_i) = \exp(-j\mathbf{q}\cdot\mathbf{v}_i)$, divided by the phase differences $\alpha_i - \alpha_k$ along the three edges that meet at that vertex.

This form makes two points clear. First, the denominators vanish precisely when two vertex phases coincide, $\alpha_i = \alpha_k$, that is when $\mathbf{q}$ is perpendicular to the edge $\mathbf{v}_i - \mathbf{v}_k$. The singular directions of a tetrahedron are therefore the planes in $\mathbf{q}$ space perpendicular to its six edges, and a direction normal to a face, being perpendicular to all three edges of that face, lies on three of these planes at once. This reproduces the observation of \citet{croset2017} and also shows that the list in appendix~\ref{app:A} is complete: a tetrahedron has six edges, and appendix~\ref{app:A} lists six independent conditions, one for each edge (table~\ref{tab:1}). Second, although individual terms of the sum diverge when two phases coincide, the sum itself does not, because $F$ is the integral of a bounded phase factor over a finite volume (section~\ref{sec:intro}). The divergent parts of the terms that share a vanishing denominator cancel, which is why every singular condition has a finite limit, and why that limit can be obtained by integrating with the condition imposed. The rod of equation~\eqref{eq:rod} shows what happens in such a limit. When $\mathbf{q}$ is perpendicular to the rod, $\alpha_1 = \alpha_0$: each of the two terms is infinite, but their sum tends to $\ell e^{j\alpha_0}$, because the whole rod then scatters in phase. In the tetrahedron, $\mathbf{q}$ perpendicular to an edge puts the two ends of that edge in phase in the same way, and $\mathbf{q}$ normal to a face puts the three vertices of that face in phase; the corresponding terms of equation~\eqref{eq:vertexsum} combine into finite expressions of the same kind as the integrals $A_m$ introduced below.

\begin{table}[t]
\centering
\caption{The six singular conditions of the birectangular tetrahedron of appendix~\ref{app:A} and the edge to which $\mathbf{q}$ is normal in each case, with the vertices of appendix~\ref{app:A}: the base $\mathrm{A}(0,0,0)$, $\mathrm{B}(R\sin\theta,-R\cos\theta,0)$, $\mathrm{C}(-R\sin\theta,-R\cos\theta,0)$, and the apex $\mathrm{D}(0,0,H)$ directly above A. Each condition is $\mathbf{q}\cdot(\text{edge}) = 0$; for example $\mathbf{q}\cdot(\mathrm{D}-\mathrm{B}) = 0$ is $q_1 = 0$. The one-to-one correspondence with the six edges shows that no condition has been missed.}\label{tab:1}
\begin{tabular}{ll}
\toprule
Singular condition & $\mathbf{q}$ is normal to edge \\
\midrule
$q_x = 0$ & BC \\
$q_y = \tan\theta\, q_x$ & AB \\
$q_y = -\tan\theta\, q_x$ & AC \\
$q_z = 0$ & AD \\
$q_1 = 0$ & BD \\
$q_2 = 0$ & CD \\
\bottomrule
\end{tabular}
\end{table}

The limiting expressions also share a common structure. Because each slice is a scaled copy of the base, $R_z = R(1 - z/H)$, the function $S(z)$ of each of the three subunits is a combination of terms $R_z^m \exp(j\gamma R_z)$ with $m = 0$, 1 or 2, where $\gamma$ is a linear combination of the components of $\mathbf{q}$. With the substitution $u = 1 - z/H$, the integration over $z$ in equation~\eqref{eq:2} reduces to integrals of the form
\begin{equation}
A_m(w) = \int_0^1 u^m e^{jwu}\,du = \sum_{n=0}^{\infty}\frac{(jw)^n}{n!\,(n+m+1)} .
\label{eq:Am}
\end{equation}
In closed form, $A_0(w) = (e^{jw} - 1)/(jw)$, and $A_1$ and $A_2$ contain $w^2$ and $w^3$ in their denominators. These denominators vanish as $w \to 0$, while the integral itself obviously stays finite, $A_m(0) = 1/(m + 1)$. The apparent first-, second- and third-order singularities that appear throughout appendices~\ref{app:A} to~\ref{app:C} are exactly of this kind: each limiting expression in the appendices is an $A_m$ evaluated at $w = 0$, and the power series in equation~\eqref{eq:Am} describes its behaviour close to zero.

\section{Numerical verification}\label{sec:numerics}

Every expression in appendices~\ref{app:A} to~\ref{app:C} was checked against a brute-force calculation. For a given $\mathbf{q}$, the integral of equation~\eqref{eq:1} was evaluated numerically over the volume of the same body, without any of the algebra used in the derivations: each tetrahedron was integrated with a standard high-accuracy rule (Gauss--Legendre quadrature with 48 points along each of three directions), and the square pyramid was split into two tetrahedra. This calculation is slow but reliable: its result changes by less than $10^{-13}$ when the number of points is reduced to 16, and it reproduces the volume at $\mathbf{q} = 0$ to within $10^{-14}$. For each case, 72 scattering vectors satisfying the singular condition were drawn at random, for three different shapes of each subunit, and the relative difference $|F_{\mathrm{formula}} - F_{\mathrm{numerical}}|/|F_{\mathrm{numerical}}|$ was recorded. Table~\ref{tab:2} lists the largest value for each case. All lie between $1\times10^{-14}$ and $1\times10^{-12}$. All calculations were done in double-precision (IEEE 754) arithmetic, which keeps about 16 significant digits, with Python 3.11.7 and NumPy 1.26.4 on an HP Z2 Tower G9 workstation (Intel Core i7-13700K processor, 32 GB memory) running Windows 11 Enterprise (64-bit). Differences of the size found mean that the formulas agree with the brute-force result in every digit that is computed, apart from the last few lost to round-off.

Two further checks were made. First, each limiting expression was approached from the more general expression it was derived from, by moving $\mathbf{q}$ a small distance $\delta$ off the singular condition, from $\delta = 10^{-2}$ to $10^{-3}$. In every case the two expressions approach each other smoothly, their difference shrinking in proportion to $\delta$ or $\delta^2$. Second, the same bodies were computed with an implementation of Wuttke's divergence-theorem algorithm \citep{wuttke2017}, which is built in an entirely different way; after conversion to the sign convention of equation~\eqref{eq:1}, it agrees with the general-case expressions, equations~\eqref{eq:7}, \eqref{eq:15} and~\eqref{eq:25}, to $2\times10^{-13}$ or better at 72 random scattering vectors per subunit.

\begin{table}[t]
\centering
\caption{Largest relative difference between each expression of appendices~\ref{app:A} to~\ref{app:C} and a brute-force numerical integration of equation~\eqref{eq:1} over the same body, for 72 scattering vectors per case (three for $\mathbf{q} = 0$) and three shapes per subunit. Subunit A is the birectangular tetrahedron, B the triangular pyramid and C the square pyramid; cases without an equation number are identified by their appendix section.}\label{tab:2}
\begin{tabular}{llll}
\toprule
Subunit & Equation & Condition & Largest relative difference \\
\midrule
A & \eqref{eq:7} & general & $1.4\times10^{-13}$ \\
A & \eqref{eq:8} & $q_x = 0$ & $1.6\times10^{-13}$ \\
A & \eqref{eq:9} & $q_x = 0$, $q_z = 0$ & $1.1\times10^{-13}$ \\
A & \eqref{eq:10} & $q_x = 0$, $q_1 = 0$ & $3.4\times10^{-14}$ \\
A & \eqref{eq:11} & $q_x = q_y = 0$ & $3.2\times10^{-14}$ \\
A & \eqref{eq:12} & $\mathbf{q} = 0$ & $1.1\times10^{-14}$ \\
A & \eqref{eq:13} & $q_y = \tan\theta\, q_x$ & $3.9\times10^{-14}$ \\
A & \ref{sec:A.2.1.2} & $q_y = \tan\theta\, q_x$, $q_1 = 0$ & $8.7\times10^{-14}$ \\
A & \ref{sec:A.2.2} & $q_y = \tan\theta\, q_x$, $q_z = 0$ & $5.3\times10^{-14}$ \\
B & \eqref{eq:15} & general & $3.1\times10^{-14}$ \\
B & \eqref{eq:16} & $q_x = 0$ & $3.1\times10^{-14}$ \\
B & \eqref{eq:17} & $q_x = 0$, $q_1 = 0$ & $3.1\times10^{-14}$ \\
B & \eqref{eq:18} & $q_x = 0$, $q_2 = 0$ & $4.1\times10^{-14}$ \\
B & \eqref{eq:19} & $q_x = q_y = 0$ & $3.8\times10^{-14}$ \\
B & \eqref{eq:20} & $\mathbf{q} = 0$ & $1.1\times10^{-14}$ \\
B & \eqref{eq:21} & $q_x = \sqrt{3}\, q_y$ & $2.4\times10^{-13}$ \\
B & \eqref{eq:22} & $q_x = \sqrt{3}\, q_y$, $q_1 = 0$ & $4.9\times10^{-14}$ \\
B & \eqref{eq:23} & $q_x = \sqrt{3}\, q_y$, $q_2 = 0$ & $7.8\times10^{-14}$ \\
C & \eqref{eq:25} & general & $8.7\times10^{-14}$ \\
C & \eqref{eq:26} & $q_x = 0$ & $9.9\times10^{-13}$ \\
C & \eqref{eq:27} & $q_x = 0$, $q_1 = 0$ & $3.2\times10^{-14}$ \\
C & \eqref{eq:28} & $q_x = 0$, $q_2 = 0$ & $4.0\times10^{-14}$ \\
C & \eqref{eq:29} & $q_x = q_y = 0$ & $5.2\times10^{-14}$ \\
C & \eqref{eq:30} & $\mathbf{q} = 0$ & $1.1\times10^{-14}$ \\
\bottomrule
\end{tabular}
\end{table}

The checks above test each expression on its own singular condition. Table~\ref{tab:3} shows what happens just next to a singular direction, the second practical point made in the Introduction. A general-case expression is evaluated at a distance $\delta$ from a singular direction and compared with the brute-force result. Close to the singular direction the expression is the small difference of two large, nearly equal numbers; because the computer keeps only about 16 digits, the leading digits cancel and the round-off error is magnified. Where the denominator vanishes linearly, as for equations~\eqref{eq:7}, \eqref{eq:15} and~\eqref{eq:25} approached as $q_x \to 0$, about one digit is lost each time $\delta$ shrinks by a factor of 10. Where it vanishes quadratically, as for equation~\eqref{eq:8} approached as $q_1 \to 0$, two digits are lost per factor of 10, and by $\delta = 10^{-8}$ no correct digit is left. The brute-force calculation, and equation~\eqref{eq:vertexsum} evaluated as described below, are not affected and stay accurate to about $10^{-14}$ throughout.

\begin{table}[t]
\centering
\caption{Relative error of four general-case expressions at a distance $\delta$ from a singular direction, compared with brute-force numerical integration. Equation~\eqref{eq:8} is evaluated in the $q_x = 0$ plane as $q_1 \to 0$, where its denominator vanishes quadratically; the other three are evaluated as $q_x \to 0$, where their denominators vanish linearly. The last column is the largest error, over the same four cases, of equation~\eqref{eq:vertexsum} evaluated with the matrix exponential of equation~\eqref{eq:matexp}, which contains no denominators.}\label{tab:3}
\begin{tabular}{llllll}
\toprule
$\delta$ & Eq.~\eqref{eq:7} & Eq.~\eqref{eq:8} & Eq.~\eqref{eq:15} & Eq.~\eqref{eq:25} & Eq.~\eqref{eq:matexp} \\
\midrule
$1\times10^{-1}$ & $1.3\times10^{-14}$ & $1.6\times10^{-14}$ & $5.6\times10^{-15}$ & $4.8\times10^{-15}$ & $1.2\times10^{-14}$ \\
$1\times10^{-2}$ & $8.5\times10^{-14}$ & $8.1\times10^{-13}$ & $9.3\times10^{-14}$ & $5.0\times10^{-14}$ & $1.1\times10^{-14}$ \\
$1\times10^{-3}$ & $1.2\times10^{-12}$ & $1.6\times10^{-10}$ & $2.2\times10^{-12}$ & $5.2\times10^{-13}$ & $1.1\times10^{-14}$ \\
$1\times10^{-4}$ & $8.0\times10^{-12}$ & $9.1\times10^{-9}$ & $7.5\times10^{-12}$ & $4.3\times10^{-12}$ & $1.3\times10^{-14}$ \\
$1\times10^{-5}$ & $5.6\times10^{-11}$ & $9.2\times10^{-7}$ & $8.8\times10^{-11}$ & $4.9\times10^{-11}$ & $6.6\times10^{-15}$ \\
$1\times10^{-6}$ & $1.6\times10^{-9}$ & $1.9\times10^{-4}$ & $1.0\times10^{-9}$ & $1.2\times10^{-9}$ & $1.1\times10^{-14}$ \\
$1\times10^{-7}$ & $1.6\times10^{-8}$ & $4.8\times10^{-3}$ & $1.7\times10^{-8}$ & $7.5\times10^{-9}$ & $8.4\times10^{-15}$ \\
$1\times10^{-8}$ & $8.5\times10^{-8}$ & $2.2\times10^{0}$ & $8.1\times10^{-8}$ & $5.3\times10^{-8}$ & $1.7\times10^{-14}$ \\
\bottomrule
\end{tabular}
\end{table}

In practice this leaves two options. A code based on the closed forms must switch to the limiting expressions not only on a singular direction but within a tolerance wide enough to cover the region where the general expression has already lost accuracy; the limits of appendices~\ref{app:A} to~\ref{app:C} are what it evaluates there. Alternatively, the denominators can be avoided altogether. The vertex sum of equation~\eqref{eq:vertexsum} is equal to one element of the exponential of a $4\times4$ matrix built from the four vertex phases,
\begin{equation}
F(\mathbf{q}) = 6V\left[\exp(\mathbf{M})\right]_{14},\qquad
\mathbf{M} = \begin{pmatrix} j\alpha_0 & 1 & 0 & 0\\ 0 & j\alpha_1 & 1 & 0\\ 0 & 0 & j\alpha_2 & 1\\ 0 & 0 & 0 & j\alpha_3\end{pmatrix},
\label{eq:matexp}
\end{equation}
where $[\exp(\mathbf{M})]_{14}$ is the element in the first row and fourth column. The matrix exponential is a standard function of numerical libraries (\texttt{expm} in MATLAB and in Python's SciPy), and equation~\eqref{eq:matexp} involves no division, so it stays accurate in every direction, on and near the singular ones and at $\mathbf{q} = 0$, without any special cases. This is the form we recommend for an implementation; the amplitude of a polyhedron built from several tetrahedra is the sum of their contributions.

Generic methods have weak spots of their own. The closed form on which Wuttke's divergence-theorem algorithm is built loses accuracy as $\mathbf{q}$ approaches zero, because the contributions of the individual faces nearly cancel there. Wuttke notes that it fails badly for $qa \lesssim 10^{-5}$, $a$ being the circumradius, which is why the algorithm switches to a power series at small $q$ \citep{wuttke2017}. In our implementation of that closed form, the relative error for the square pyramid, with $\mathbf{q}$ along the off-symmetric direction $(1,2,3)/\sqrt{14}$, is $2\times10^{-6}$ at $qa = 10^{-5}$ and of order 1 at $qa = 10^{-8}$. The general-case expression of the square pyramid, equation~\eqref{eq:25}, behaves in the same way, with errors of $7\times10^{-6}$ and about 4 at the same two points: like the other limits, the $\mathbf{q} = 0$ expressions are exact on the singular point itself, and close to it a power series or equation~\eqref{eq:matexp} is needed. \citet{wuttke2021} reports one more problem case for generic algorithms: a pyramid with a centrosymmetric base, such as the square pyramid, with $\mathbf{q}$ in the base plane, where some terms cancel and large round-off errors appear unless those terms are removed from the formulae. Equation~\eqref{eq:25} is not affected: for $q_z = 0$, and for $q_z$ between $10^{-12}$ and $10^{-4}$, it agrees with the brute-force result to $1.4\times10^{-13}$ or better. Finally, $\mathbf{q} = 0$ is the third kind of singularity in the classification of \citet{croset2017}; there $F$ equals the particle volume, the familiar forward-scattering limit.

\section{Conclusion}\label{sec:conclusion}

Previously we defined three basic subunits of regular and semi-regular polyhedra and derived their form factor amplitudes. In this report, we presented solutions for all singularities in the form factor amplitudes and analysed conditions for the singularities. The singularities appear when the scattering vector $\mathbf{q}$ is either normal to an edge or normal to a face. Since the vector normal to a face is so to edges constituting the face, some of face normal vectors were singular too.

\appendix
\makeatletter
\renewcommand\subsection{\@startsection{subsection}{2}{2em}%
  {-3.25ex\@plus -1ex \@minus -.2ex}{1.5ex \@plus .2ex}{\normalfont\large\bfseries}}
\renewcommand\subsubsection{\@startsection{subsubsection}{3}{4em}%
  {-3.25ex\@plus -1ex \@minus -.2ex}{1.5ex \@plus .2ex}{\normalfont\normalsize\bfseries}}
\renewcommand\paragraph{\@startsection{paragraph}{4}{6em}%
  {3.25ex \@plus1ex \@minus.2ex}{1ex}{\normalfont\normalsize\bfseries}}
\makeatother

\section{Birectangular tetrahedron}\label{app:A}

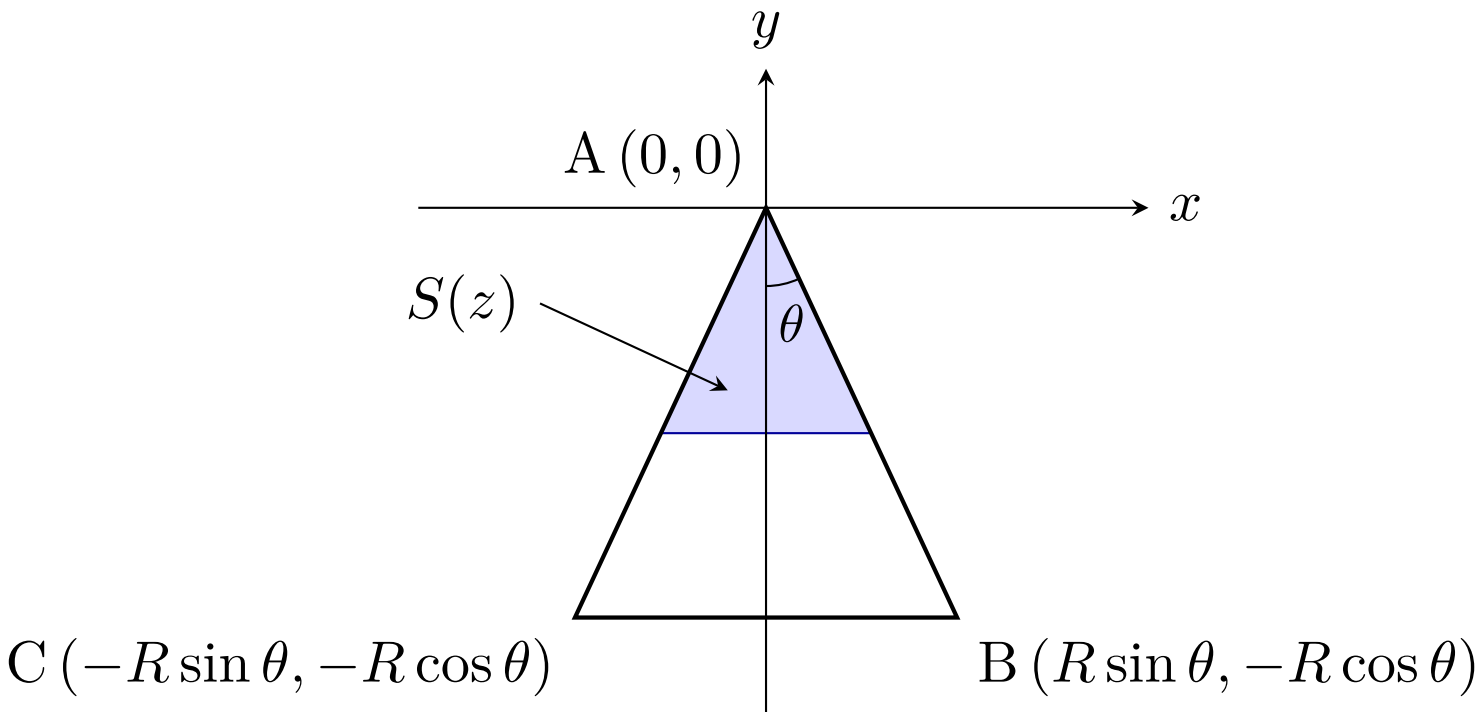
\begin{figure}[htbp]
\centering
\begin{tikzpicture}[>=stealth,scale=1.15]
  \pgfmathsetmacro{\R}{2.6}\pgfmathsetmacro{\t}{25}\pgfmathsetmacro{\s}{0.55}
  \coordinate (A) at (0,0);
  \coordinate (B) at ({\R*sin(\t)},{-\R*cos(\t)});
  \coordinate (C) at ({-\R*sin(\t)},{-\R*cos(\t)});
  \fill[blue!15] (A) -- ($(A)!\s!(B)$) -- ($(A)!\s!(C)$) -- cycle;
  \draw[blue!60!black] ($(A)!\s!(B)$) -- ($(A)!\s!(C)$);
  \draw[->] (-2,0) -- (2.2,0) node[right] {$x$};
  \draw[->] (0,-2.9) -- (0,0.8) node[above] {$y$};
  \draw[thick] (A) -- (B) -- (C) -- cycle;
  \draw (0,-0.45) arc[start angle=-90,end angle={-90+\t},radius=0.45];
  \node at ({-90+\t/2}:0.68) {\small$\theta$};
  \draw[<-] (-0.22,-1.05) -- (-1.3,-0.55) node[left] {$S(z)$};
  \node[above left] at (A) {$\mathrm{A}\,(0,0)$};
  \node[below right] at (B) {$\mathrm{B}\,(R\sin\theta,-R\cos\theta)$};
  \node[below left] at (C) {$\mathrm{C}\,(-R\sin\theta,-R\cos\theta)$};
\end{tikzpicture}
\caption{Top view of the birectangular tetrahedron. The base ABC lies in the plane $z=0$, and the apex D, at $(0,0,H)$, is directly above A. The shaded triangle is the slice $S(z)$ at height $z$: the base reduced about A by the factor $R_z/R$, with $R_z=R-Rz/H$, so that its corners follow from those of the base by replacing $R$ with $R_z$.}\label{fig:2}
\end{figure}

Four vertices of the birectangular tetrahedron are $\mathrm{A}(0,\allowbreak 0,\allowbreak 0)$, $\mathrm{B}(R\sin \theta ,\allowbreak -R\cos \theta ,\allowbreak 0)$, $\mathrm{C}(-R\sin \theta ,\allowbreak -R\cos \theta ,\allowbreak 0)$ and $\mathrm{D}(0,\allowbreak 0,\allowbreak H)$. Its volume $V$ is ${R}^{2}H\sin (2\theta )/6$. The edge AD is perpendicular to both AB and AC, so two of the three face angles at A are right angles and the faces ABD and ACD are right triangles; this is the origin of the name. The third face angle at A, $\angle\mathrm{BAC} = 2\theta$, can take any value. A slice of this polyhedron at $z$ is an isosceles triangle of which the length of the equal two sides is ${R}_{z}$ as shown in figure~\ref{fig:2}.

The integration for the triangle is

\begin{equation}
S=\int_{-{R}_{z}\cos \left(\theta \right)}^{0} \int_{-\tan \left(\theta \right)y}^{0} {e}^{-j({q}_{x}x+{q}_{y}y)}\,dx\,dy+\int_{-{R}_{z}\cos \left(\theta \right)}^{0} \int_{0}^{\tan \left(\theta \right)y} {e}^{-j({q}_{x}x+{q}_{y}y)}\,dx\,dy
\label{eq:5}
\end{equation}
at z which becomes

\begin{equation}
S(z)=\frac{-2\tan \left(\theta \right){e}^{j{R}_{z}\cos \left(\theta \right){q}_{y}}}{{q}_{x}\left({q}_{y}^{2}-{\left(\tan \left(\theta \right){q}_{x} \right)}^{2} \right)}\left({q}_{x}{e}^{-j{R}_{z}\cos \left(\theta \right){q}_{y}}-{q}_{x}\cos \left({q}_{x}{R}_{z}\sin \left(\theta \right) \right)+\frac{j{q}_{y}\sin \left({q}_{x}{R}_{z}\sin \left(\theta \right) \right)}{\tan \left(\theta \right)} \right)
\label{eq:6}
\end{equation}

The form factor amplitude $F$ is obtained by integrating $S(z)$ over $z$ with ${R}_{z}=R-Rz/H$.

\begin{equation}
F=\frac{-2H\tan \left(\theta \right){e}^{-\frac{j{q}_{z}H}{2}}}{{q}_{x}\left({q}_{y}^{2}-{\left(\tan \left(\theta \right){q}_{x} \right)}^{2} \right)}\left({q}_{x}\sinc \left(\frac{{q}_{z}H}{2} \right)-\frac{1}{2}{e}^{-\frac{j{q}_{z}H}{2}}{F}_{0} \right)
\label{eq:7}
\end{equation}
where

\begin{gather*}
{F}_{0}=\left(\frac{{q}_{y}}{\tan \left(\theta \right)}+{q}_{x} \right){e}^{\frac{j{q}_{1}H}{2}}\sinc \left(\frac{{q}_{1}H}{2} \right)-\left(\frac{{q}_{y}}{\tan \left(\theta \right)}-{q}_{x} \right){e}^{\frac{j{q}_{2}H}{2}}\sinc \left(\frac{{q}_{2}H}{2} \right) \\
{q}_{1}=\frac{R}{H}\left(\cos \left(\theta \right){q}_{y}-\sin \left(\theta \right){q}_{x} \right)+{q}_{z} \\
{q}_{2}=\frac{R}{H}\left(\cos \left(\theta \right){q}_{y}+\sin \left(\theta \right){q}_{x} \right)+{q}_{z}
\end{gather*}
and

\begin{equation*}
\sinc(x)=\begin{cases}\sin(x)/x & x\neq 0\\ 1 & x=0\end{cases}
\end{equation*}

This function has singularities in the following conditions.

\subsection{When $q_{x}=0$}\label{sec:A.1}

For this condition, we redefine:

\begin{gather*}
{q}_{0}={q}_{y}R\cos \left(\theta \right) \\
{q}_{1}={q}_{0}+H{q}_{z}
\end{gather*}

\subsubsection{When $q_{y}\neq 0$}\label{sec:A.1.1}

\begin{equation}
F=\frac{-2\tan \left(\theta \right)}{{q}_{y}^{2}}{F}_{0}
\label{eq:8}
\end{equation}
and

\begin{equation*}
{F}_{0}=\frac{j\left({e}^{-j{q}_{z}H}-1 \right)}{{q}_{z}}+\frac{\left(j{q}_{0}-1 \right){e}^{j{q}_{0}}}{{q}_{1}}H\left(\sin \left({q}_{1} \right)+j\left(\cos \left({q}_{1} \right)-1 \right) \right)-\frac{j{q}_{0}{e}^{j{q}_{0}}}{{q}_{1}^{2}}H\left({e}^{-j{q}_{1}}\left(1+j{q}_{1} \right)-1 \right)
\end{equation*}

\paragraph{When $q_{z}=0$}\label{sec:A.1.1.1}

The vector $\mathbf{q}$ is additionally normal to the edge AD. It is also parallel to a face ABC.

\begin{equation}
{F}_{0}=H\left(1+\frac{\left({q}_{0}{e}^{j{q}_{0}}+2j{e}^{j{q}_{0}}-2j \right)}{{q}_{0}} \right)
\label{eq:9}
\end{equation}

\paragraph{When $q_{1}$ is 0}\label{sec:A.1.1.2}

\begin{equation}
{F}_{0}=\frac{j\left({e}^{-j{q}_{z}H}-1 \right)}{{q}_{z}}+H\left(\frac{j{q}_{0}}{2}-1 \right){e}^{j{q}_{0}}
\label{eq:10}
\end{equation}

\subsubsection{When $q_{y}=0$}\label{sec:A.1.2}

\begin{equation}
F={\left(R\cos \left(\theta \right) \right)}^{2}\tan (\theta ){F}_{0}
\label{eq:11}
\end{equation}

\paragraph{When $q_{z}\neq 0$}\label{sec:A.1.2.1}

\begin{equation*}
{F}_{0}=\frac{j\left({e}^{-j{q}_{z}H}-1 \right)}{{q}_{z}}-\frac{2}{H{q}_{z}^{2}}\left({e}^{-j{q}_{z}H}\left(j{q}_{z}H+1 \right)-1 \right)+\frac{\left({e}^{-j{q}_{z}H}\left(H{q}_{z}\left(2+jH{q}_{z} \right)-2j \right)+2j \right)}{{H}^{2}{q}_{z}^{3}}
\end{equation*}

\paragraph{When $q_{z}=0$}\label{sec:A.1.2.2}

\begin{equation}
F=V
\label{eq:12}
\end{equation}

\subsection{When $q_{y}=\tan \left(\theta \right)q_{x}$}\label{sec:A.2}

In this condition, $\mathbf{q}$ is normal to an edge AB.

\begin{equation}
F=\frac{j}{{q}_{x}^{2}\tan \left(\theta \right)}{F}_{0}
\label{eq:13}
\end{equation}

\subsubsection{When $q_{z}\neq 0$}\label{sec:A.2.1}

For this condition, we redefine:

\begin{gather*}
{q}_{0}={q}_{x}R\sin \left(\theta \right) \\
{q}_{1}=2{q}_{0}+H{q}_{z}
\end{gather*}

\paragraph{When $q_{1}$ is not 0}\label{sec:A.2.1.1}

\begin{equation*}
{F}_{0}=\frac{1}{{q}_{z}}\left(\frac{1}{2}{e}^{-j{q}_{z}H}-\frac{1}{2}-j{q}_{0}-\frac{{q}_{0}}{H{q}_{z}}\left({e}^{-j{q}_{z}H}-1 \right) \right)-\frac{H({e}^{j(2{q}_{0}-{q}_{1})}-{e}^{2j{q}_{0}})}{2{q}_{1}}
\end{equation*}

\paragraph{When $q_{1}$ is 0}\label{sec:A.2.1.2}

In this condition, $\mathbf{q}$ is additionally normal to the edge CD.

\begin{equation*}
{F}_{0}=\left(\frac{1}{2}+j{q}_{0} \right)\frac{\left({e}^{-j{q}_{z}H}-1 \right)}{{q}_{z}}-\frac{{q}_{0}\left({e}^{-j{q}_{z}H}\left(1+jH{q}_{z} \right)-1 \right)}{H{q}_{z}^{2}}+\frac{jH}{2}{e}^{2j{q}_{0}}
\end{equation*}

\subsubsection{When $q_{z}=0$}\label{sec:A.2.2}

\begin{equation*}
{F}_{0}=\frac{H}{2}\left({q}_{0}-j-\frac{1-{e}^{2j{q}_{0}}}{2{q}_{0}} \right)
\end{equation*}

\section{Triangular Pyramid (Triangular cone)}\label{app:B}

\begin{figure}[htbp]
\centering
\begin{tikzpicture}[>=stealth,scale=1.05]
  \pgfmathsetmacro{\R}{2}\pgfmathsetmacro{\s}{0.5}
  \coordinate (O) at (0,0);
  \coordinate (A) at (0,{2*\R/sqrt(3)});
  \coordinate (B) at (\R,{-\R/sqrt(3)});
  \coordinate (C) at (-\R,{-\R/sqrt(3)});
  \fill[blue!15] ($(O)!\s!(A)$) -- ($(O)!\s!(B)$) -- ($(O)!\s!(C)$) -- cycle;
  \draw[blue!60!black] ($(O)!\s!(A)$) -- ($(O)!\s!(B)$) -- ($(O)!\s!(C)$) -- cycle;
  \draw[->] (-2.6,0) -- (2.8,0) node[right] {$x$};
  \draw[->] (0,-1.7) -- (0,3.0) node[above] {$y$};
  \draw[thick] (A) -- (B) -- (C) -- cycle;
  \node at (0.42,-0.3) {\small$S(z)$};
  \node[right=2pt] at (A) {$\mathrm{A}\,(0,2R/\sqrt{3})$};
  \node[below right] at (B) {$\mathrm{B}\,(R,-R/\sqrt{3})$};
  \node[below left] at (C) {$\mathrm{C}\,(-R,-R/\sqrt{3})$};
\end{tikzpicture}
\caption{Top view of the triangular pyramid. The base ABC lies in the plane $z=0$, and the apex D, at $(0,0,H)$, is above the centre of the base. The shaded triangle is the slice $S(z)$ at height $z$: the base reduced about the $z$ axis by the factor $R_z/R$, with $R_z=R-Rz/H$, i.e.\ a regular triangle of edge $2R_z$.}\label{fig:3}
\end{figure}
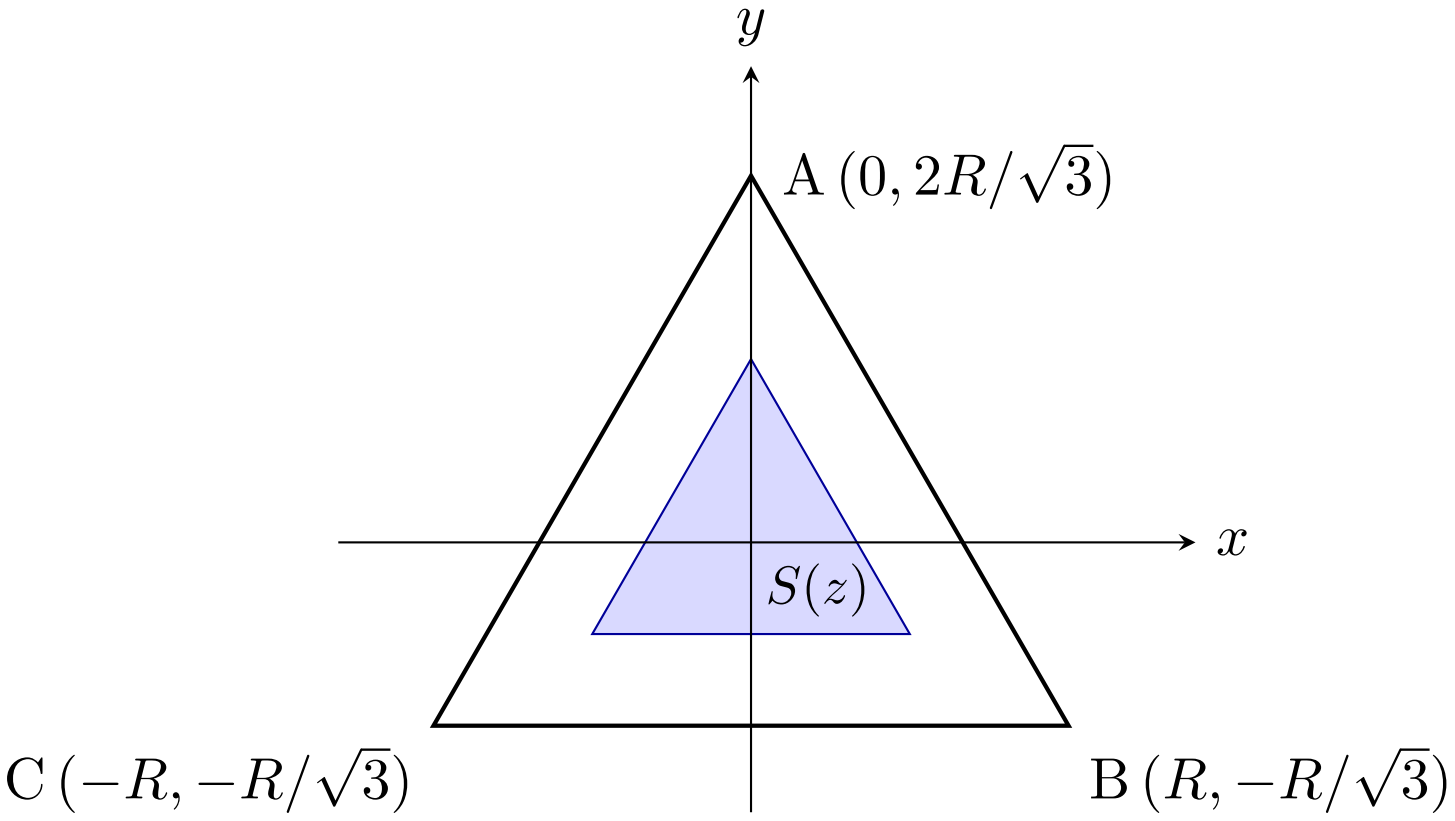

Four vertices of the triangular pyramid are A$\left(0,\allowbreak \frac{2R}{\sqrt{3}},\allowbreak 0 \right)$, B$\left(R,\allowbreak -\frac{R}{\sqrt{3}},\allowbreak 0 \right)$, C$\left(-R,\allowbreak -\frac{R}{\sqrt{3}},\allowbreak 0 \right)$ and D$(0,\allowbreak 0,\allowbreak H)$. Its volume $V$ is ${R}^{2}H/\sqrt{3}$. When it is a regular tetrahedron, $H=\frac{2\sqrt{2}R}{\sqrt{3}}$. A slice of this polyhedron at z is a regular triangle of which edge length is $2{R}_{z}$ as shown in figure~\ref{fig:3}.

The integration of the triangle in figure~\ref{fig:3} leads to

\begin{equation}
S(z)=\frac{2\sqrt{3}{e}^{\frac{j{R}_{z}}{\sqrt{3}}{q}_{y}}}{{q}_{x}\left({q}_{x}^{2}-3{q}_{y}^{2} \right)}\left({q}_{x}{e}^{-j{R}_{z}\sqrt{3}{q}_{y}}-{q}_{x}\cos \left({q}_{x}{R}_{z} \right)+j\sqrt{3}{q}_{y}\sin \left({q}_{x}{R}_{z} \right) \right)
\label{eq:14}
\end{equation}

And the form factor amplitude of a triangular pyramid is

\begin{multline}
F=\frac{\sqrt{3}H}{{q}_{x}\left({q}_{x}^{2}-3{q}_{y}^{2} \right)}{e}^{-j{q}_{z}H}\biggl(2{q}_{x}\sinc \left({q}_{3}H \right){e}^{-j{q}_{3}H}-\left({q}_{x}+\sqrt{3}{q}_{y} \right)\sinc \left({q}_{1}H \right){e}^{j{q}_{1}H} \\ -\left({q}_{x}-\sqrt{3}{q}_{y} \right)\sinc \left({q}_{2}H \right){e}^{j{q}_{2}H} \biggr)
\label{eq:15}
\end{multline}
where

\begin{gather*}
{q}_{1}=\frac{1}{2}\left(\frac{R}{\sqrt{3}H}({q}_{y}-\sqrt{3}{q}_{x})+{q}_{z} \right) \\
{q}_{2}=\frac{1}{2}\left(\frac{R}{\sqrt{3}H}({q}_{y}+\sqrt{3}{q}_{x})+{q}_{z} \right) \\
{q}_{3}=\frac{1}{2}\left(\frac{R}{\sqrt{3}H}2{q}_{y}-{q}_{z} \right)
\end{gather*}

\subsection{When $q_{x}=0$}\label{sec:B.1}

\subsubsection{When $q_{y}\neq 0$}\label{sec:B.1.1}

For this condition, we redefine:

\begin{gather*}
{q}_{0}=\frac{R}{\sqrt{3}}{q}_{y} \\
{q}_{1}=\frac{{q}_{0}}{H}+{q}_{z} \\
{q}_{2}=-\frac{2{q}_{0}}{H}+{q}_{z}
\end{gather*}

\paragraph{When both $q_{1}$ and $q_{2}$ are not 0}\label{sec:B.1.1.1}

\begin{multline}
F=\frac{2}{\sqrt{3}{q}_{y}^{2}}\biggl(\frac{\left(3{q}_{0}+j \right){e}^{j{q}_{0}}\left({e}^{-jH{q}_{1}}-1 \right)}{{q}_{1}} \\ +\frac{3j{q}_{0}{e}^{j{q}_{0}}\left((1+jH{q}_{1}){e}^{-jH{q}_{1}}-1 \right)}{H{q}_{1}^{2}}+\frac{j}{{q}_{2}}\left({e}^{jH{q}_{2}}-1 \right){e}^{-j(2{q}_{0}+H{q}_{2})} \biggr)
\label{eq:16}
\end{multline}

\paragraph{When $q_{1}$ is 0}\label{sec:B.1.1.2}

\begin{equation}
F=\frac{2}{\sqrt{3}{q}_{y}^{2}}\left(\left(1-\frac{3}{2}j{q}_{0} \right){e}^{j{q}_{0}}H+\frac{j}{{q}_{2}}\left({e}^{jH{q}_{2}}-1 \right){e}^{-j(2{q}_{0}+H{q}_{2})} \right)
\label{eq:17}
\end{equation}

\paragraph{When $q_{2}$ is 0}\label{sec:B.1.1.3}

\begin{equation}
F=\frac{2}{\sqrt{3}{q}_{y}^{2}}\left(\frac{\left(3{q}_{0}+j \right){e}^{j{q}_{0}}\left({e}^{-jH{q}_{1}}-1 \right)}{{q}_{1}}+\frac{3j{q}_{0}{e}^{j{q}_{0}}\left((1+jH{q}_{1}){e}^{-jH{q}_{1}}-1 \right)}{H{q}_{1}^{2}}-{e}^{-2j{q}_{0}}H \right)
\label{eq:18}
\end{equation}

\subsubsection{When $q_{y}=0$}\label{sec:B.1.2}

\paragraph{When $q_{z}\neq 0$}\label{sec:B.1.2.1}

\begin{equation}
F=-2\sqrt{3}j{\left(\frac{R}{H} \right)}^{2}\left({e}^{-j{q}_{z}H}+j{q}_{z}H+\frac{{\left({q}_{z}H \right)}^{2}}{2}-1 \right){q}_{z}^{-3}
\label{eq:19}
\end{equation}

\paragraph{When $q_{z}=0$}\label{sec:B.1.2.2}

\begin{equation}
F=V
\label{eq:20}
\end{equation}

\subsection{When $q_{x}^{2}-3q_{y}^{2}=0$}\label{sec:B.2}

For this condition, we redefine:

\begin{gather*}
{q}_{0}=2\sqrt{3}R{q}_{y} \\
{q}_{1}=\frac{{q}_{0}}{3H}-{q}_{z} \\
{q}_{2}=\frac{2{q}_{0}}{3H}+{q}_{z}
\end{gather*}

\subsubsection{When both $q_{1}$ and $q_{2}$ are not 0}\label{sec:B.2.1}

\begin{multline}
F=-\frac{\sqrt{3}}{6{q}_{y}^{2}}\biggl(\frac{\left({q}_{0}-j \right){e}^{-\frac{j{q}_{0}}{3}}\left(1-{e}^{jH{q}_{1}} \right)}{{q}_{1}} \\ +\frac{{q}_{0}{e}^{-\frac{j{q}_{0}}{3}}\left((j+H{q}_{1}){e}^{jH{q}_{1}}-j \right)}{H{q}_{1}^{2}}+\frac{j}{{q}_{2}}\left(1-{e}^{jH{q}_{2}} \right){e}^{j(\frac{2}{3}{q}_{0}-H{q}_{2})} \biggr)
\label{eq:21}
\end{multline}

\subsubsection{When $q_{1}$ is 0}\label{sec:B.2.2}

\begin{equation}
F=-\frac{\sqrt{3}}{6{q}_{y}^{2}}\left(-\left(1+\frac{j{q}_{0}}{2} \right){e}^{-j\frac{{q}_{0}}{3}}H+\frac{j}{{q}_{2}}\left(1-{e}^{jH{q}_{2}} \right){e}^{j\left(\frac{2{q}_{0}}{3}-H{q}_{2} \right)} \right)
\label{eq:22}
\end{equation}

\subsubsection{When $q_{2}$ is 0}\label{sec:B.2.3}

\begin{equation}
F=-\frac{\sqrt{3}}{6{q}_{y}^{2}}\left(\frac{\left({q}_{0}-j \right){e}^{-\frac{j{q}_{0}}{3}}\left(1-{e}^{jH{q}_{1}} \right)}{{q}_{1}}+\frac{{q}_{0}{e}^{-\frac{j{q}_{0}}{3}}\left((j+H{q}_{1}){e}^{jH{q}_{1}}-j \right)}{H{q}_{1}^{2}}+{e}^{\frac{2}{3}j{q}_{0}}H \right)
\label{eq:23}
\end{equation}

\section{Square Pyramid (Tetragonal cone)}\label{app:C}

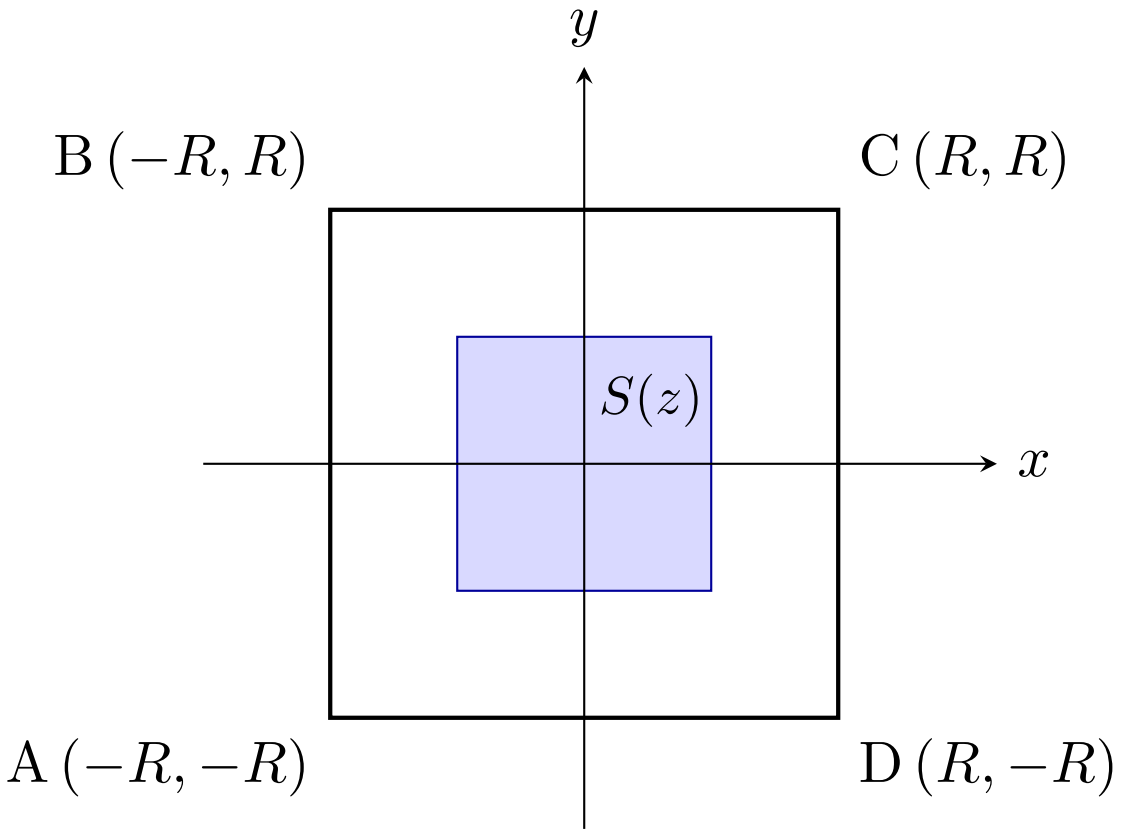
\begin{figure}[htbp]
\centering
\begin{tikzpicture}[>=stealth,scale=1.05]
  \pgfmathsetmacro{\R}{1.6}\pgfmathsetmacro{\s}{0.5}
  \fill[blue!15] ({-\s*\R},{-\s*\R}) rectangle ({\s*\R},{\s*\R});
  \draw[blue!60!black] ({-\s*\R},{-\s*\R}) rectangle ({\s*\R},{\s*\R});
  \draw[->] (-2.4,0) -- (2.6,0) node[right] {$x$};
  \draw[->] (0,-2.3) -- (0,2.5) node[above] {$y$};
  \draw[thick] (-\R,-\R) rectangle (\R,\R);
  \node at (0.42,0.4) {\small$S(z)$};
  \node[below left] at (-\R,-\R) {$\mathrm{A}\,(-R,-R)$};
  \node[above left] at (-\R,\R) {$\mathrm{B}\,(-R,R)$};
  \node[above right] at (\R,\R) {$\mathrm{C}\,(R,R)$};
  \node[below right] at (\R,-\R) {$\mathrm{D}\,(R,-R)$};
\end{tikzpicture}
\caption{Top view of the square pyramid. The base ABCD lies in the plane $z=0$, and the apex E, at $(0,0,H)$, is above the centre of the base. The shaded square is the slice $S(z)$ at height $z$, of edge $2R_z$ with $R_z=R-Rz/H$.}\label{fig:4}
\end{figure}

Five vertices of a square pyramid are A$(-R,\allowbreak -R,\allowbreak 0)$, B$(-R,\allowbreak R,\allowbreak 0)$ , C$(R,\allowbreak R,\allowbreak 0),\allowbreak $ D$(R,\allowbreak -R,\allowbreak 0)$ and E$(0,\allowbreak 0,\allowbreak H)$. Its volume $V$ is $4{R}^{2}H/3$. The base edge length of the pyramid is $2R$. A slice of this polyhedron at $z$ is a square of which edge length is 2${R}_{z}$ as shown in figure~\ref{fig:4}.

In general case, the integration leads to

\begin{gather}
S(z)={\left(2{R}_{z} \right)}^{2}\sinc \left({q}_{x}{R}_{z} \right)\sinc ({q}_{y}{R}_{z}) \label{eq:24} \\
\begin{split}F={}&\frac{H}{{q}_{x}{q}_{y}}\Bigl({K}_{1}\cos \left(\left({q}_{x}-{q}_{y} \right)R \right)+{K}_{2}\sin \left(\left({q}_{x}-{q}_{y} \right)R \right)\\&-{K}_{3}\cos \left(\left({q}_{x}+{q}_{y} \right)R \right)-{K}_{4}\sin \left(\left({q}_{x}+{q}_{y} \right)R \right)\Bigr)\end{split} \label{eq:25}
\end{gather}
where

\begin{gather*}
{K}_{1}=\sinc \left({q}_{1}H \right){e}^{j{q}_{1}H}+\sinc \left({q}_{2}H \right){e}^{-j{q}_{2}H} \\
{K}_{2}=-j\sinc \left({q}_{1}H \right){e}^{j{q}_{1}H}+j\sinc \left({q}_{2}H \right){e}^{-j{q}_{2}H} \\
{K}_{3}=\sinc \left({q}_{3}H \right){e}^{j{q}_{3}H}+\sinc \left({q}_{4}H \right){e}^{-j{q}_{4}H} \\
{K}_{4}=-j\sinc \left({q}_{3}H \right){e}^{j{q}_{3}H}+j\sinc \left({q}_{4}H \right){e}^{-j{q}_{4}H}
\end{gather*}
and

\begin{gather*}
{q}_{1}=\frac{1}{2}\left(\frac{R}{H}\left({q}_{x}-{q}_{y} \right)-{q}_{z} \right) \\
{q}_{2}=\frac{1}{2}\left(\frac{R}{H}\left({q}_{x}-{q}_{y} \right)+{q}_{z} \right) \\
{q}_{3}=\frac{1}{2}\left(\frac{R}{H}\left({q}_{x}+{q}_{y} \right)-{q}_{z} \right) \\
{q}_{4}=\frac{1}{2}\left(\frac{R}{H}\left({q}_{x}+{q}_{y} \right)+{q}_{z} \right)
\end{gather*}

\subsection{When $q_{x}=0$ and $q_{y}\neq 0$}\label{sec:C.1}

For this condition, we redefine:

\begin{gather*}
{q}_{1}=-\frac{R}{H}{q}_{y}+{q}_{z} \\
{q}_{2}=\frac{R}{H}{q}_{y}+{q}_{z}
\end{gather*}

\subsubsection{When both $q_{1}$ and $q_{2}$ are not 0}\label{sec:C.1.1}

\begin{equation}
F=\frac{2Rj}{{q}_{y}}{e}^{-j{q}_{z}H}\left(-\frac{j{e}^{j{q}_{1}H}}{{q}_{1}}+\frac{j{e}^{j{q}_{2}H}}{{q}_{2}}-\frac{1-{e}^{j{q}_{1}H}}{{q}_{1}^{2}H}+\frac{1-{e}^{j{q}_{2}H}}{{q}_{2}^{2}H} \right)
\label{eq:26}
\end{equation}

\subsubsection{When $q_{1}$ is 0}\label{sec:C.1.2}

\begin{equation}
F=\frac{2Rj}{{q}_{y}}{e}^{-j{q}_{z}H}\left(\frac{H}{2}+\frac{j{e}^{j{q}_{2}H}}{{q}_{2}}+\frac{1-{e}^{j{q}_{2}H}}{{q}_{2}^{2}H} \right)
\label{eq:27}
\end{equation}

\subsubsection{When $q_{2}$ is 0}\label{sec:C.1.3}

In this condition, $\mathbf{q}$ is additionally normal to edges AE, and DE. It is also normal to a face ADE.

\begin{equation}
F=-\frac{2Rj}{{q}_{y}}{e}^{-j{q}_{z}H}\left(\frac{H}{2}+\frac{j{e}^{j{q}_{1}H}}{{q}_{1}}+\frac{1-{e}^{j{q}_{1}H}}{{q}_{1}^{2}H} \right)
\label{eq:28}
\end{equation}

\subsection{When $q_{y}=0$ and $q_{x}\neq 0$}\label{sec:C.2}

Swapping ${q}_{y}$ with ${q}_{x}$ from equations~\eqref{eq:26} to~\eqref{eq:28} would do the work.

\subsection{When $q_{x}=0$ and $q_{y}=0$}\label{sec:C.3}

\subsubsection{When $q_{z}\neq 0$}\label{sec:C.3.1}

\begin{equation}
F=4{R}^{2}\left(\frac{j\left({E}_{z}-1 \right)}{{q}_{z}}+\frac{2\left(1-{E}_{z}\left(1+jH{q}_{z} \right) \right)}{H{q}_{z}^{2}}+\frac{{E}_{z}\left(H{q}_{z}\left(2+jH{q}_{z} \right)-2j \right)+2j}{{H}^{2}{q}_{z}^{3}} \right),\quad {E}_{z}=e^{-jq_zH}
\label{eq:29}
\end{equation}

\subsubsection{When $q_{z}=0$}\label{sec:C.3.2}

\begin{equation}
F=V
\label{eq:30}
\end{equation}

\section*{Acknowledgements}
This research used resources of the Advanced Photon Source, a U.S. Department of Energy (DOE) Office of Science User Facility operated for the DOE Office of Science by Argonne National Laboratory under Contract No. DE-AC02-06CH11357. This paper was reviewed by the Claude Opus 5 model (Anthropic), which verified the derivations numerically and suggested corrections.

\bibliographystyle{plainnat}
\bibliography{refs}

@article{chourou2013,
  author  = {Chourou, S. T. and Sarje, A. and Li, X. S. and Chan, E. R. and Hexemer, A.},
  title   = {{HipGISAXS}: a high-performance computing code for simulating grazing-incidence {X}-ray scattering data},
  journal = {J. Appl. Crystallogr.},
  volume  = {46},
  pages   = {1781--1795},
  year    = {2013},
  doi     = {10.1107/S0021889813025843}
}

@article{pospelov2020,
  author  = {Pospelov, G. and {Van Herck}, W. and Burle, J. and {Carmona Loaiza}, J. M. and Durniak, C. and Fisher, J. M. and Ganeva, M. and Yurov, D. and Wuttke, J.},
  title   = {{BornAgain}: software for simulating and fitting grazing-incidence small-angle scattering},
  journal = {J. Appl. Crystallogr.},
  volume  = {53},
  pages   = {262--276},
  year    = {2020},
  doi     = {10.1107/S1600576719016789}
}

@misc{wuttke2017,
  author = {Wuttke, J.},
  title  = {Form factor ({F}ourier shape transform) of polygon and polyhedron},
  year   = {2017},
  note   = {arXiv:1703.00255 [math-ph]}
}

@article{langille2012,
  author  = {Langille, M. R. and Personick, M. L. and Zhang, J. and Mirkin, C. A.},
  title   = {Defining rules for the shape evolution of gold nanoparticles},
  journal = {J. Am. Chem. Soc.},
  volume  = {134},
  pages   = {14542--14554},
  year    = {2012},
  doi     = {10.1021/ja305245g}
}

@article{oh2020,
  author  = {Oh, M. H. and Cho, M. G. and Chung, D. Y. and Park, I. and Kwon, Y. P. and Ophus, C. and Kim, D. and Kim, M. G. and Jeong, B. and Gu, X. W. and Jo, J. and Yoo, J. M. and Hong, J. and McMains, S. and Kang, K. and Sung, Y.-E. and Alivisatos, A. P. and Hyeon, T.},
  title   = {Design and synthesis of multigrain nanocrystals via geometric misfit strain},
  journal = {Nature},
  volume  = {577},
  pages   = {359--363},
  year    = {2020},
  doi     = {10.1038/s41586-019-1899-3}
}

@article{senesi2015a,
  author  = {Senesi, A. and Lee, B.},
  title   = {Small-angle scattering function of polyhedral particles},
  journal = {J. Appl. Crystallogr.},
  volume  = {48},
  pages   = {565--577},
  year    = {2015},
  doi     = {10.1107/S1600576715002964}
}

@article{senesi2015b,
  author  = {Senesi, A. J. and Lee, B.},
  title   = {Small-angle scattering of particle assemblies},
  journal = {J. Appl. Crystallogr.},
  volume  = {48},
  pages   = {1172--1182},
  year    = {2015},
  doi     = {10.1107/S1600576715011474}
}

@article{croset2017,
  author  = {Croset, B.},
  title   = {Form factor of any polyhedron: a general compact formula and its singularities},
  journal = {J. Appl. Crystallogr.},
  volume  = {50},
  pages   = {1245--1255},
  year    = {2017},
  doi     = {10.1107/S1600576717010147}
}

@article{croset2018,
  author  = {Croset, B.},
  title   = {Form factor of rounded objects: the sections method},
  journal = {J. Appl. Crystallogr.},
  volume  = {51},
  pages   = {1005--1012},
  year    = {2018},
  doi     = {10.1107/S1600576718007239}
}

@article{li2011,
  author  = {Li, X. and Shew, C.-Y. and He, L. and Meilleur, F. and Myles, D. A. A. and Liu, E. and Zhang, Y. and Smith, G. S. and Herwig, K. W. and Pynn, R. and Chen, W.-R.},
  title   = {Scattering functions of {P}latonic solids},
  journal = {J. Appl. Crystallogr.},
  volume  = {44},
  pages   = {545--557},
  year    = {2011},
  doi     = {10.1107/S0021889811011691}
}

@article{lazzari2002,
  author  = {Lazzari, R.},
  title   = {{IsGISAXS}: a program for grazing-incidence small-angle {X}-ray scattering analysis of supported islands},
  journal = {J. Appl. Crystallogr.},
  volume  = {35},
  pages   = {406--421},
  year    = {2002},
  doi     = {10.1107/S0021889802006088}
}

@article{renaud2009,
  author  = {Renaud, G. and Lazzari, R. and Leroy, F.},
  title   = {Probing surface and interface morphology with grazing incidence small angle {X}-ray scattering},
  journal = {Surf. Sci. Rep.},
  volume  = {64},
  pages   = {255--380},
  year    = {2009},
  doi     = {10.1016/j.surfrep.2009.07.002}
}

@article{debye1915,
  author  = {Debye, P.},
  title   = {Zerstreuung von {R}{\"o}ntgenstrahlen},
  journal = {Ann. Phys.},
  volume  = {351},
  pages   = {809--823},
  year    = {1915},
  doi     = {10.1002/andp.19153510606}
}

@book{guinier1955,
  author    = {Guinier, A. and Fournet, G.},
  title     = {Small-Angle Scattering of {X}-rays},
  series    = {Structure of Matter Series},
  publisher = {Wiley},
  address   = {New York},
  year      = {1955}
}

@article{komrska1982,
  author  = {Komrska, J.},
  title   = {Simple derivation of formulas for {F}raunhofer diffraction at polygonal apertures},
  journal = {J. Opt. Soc. Am.},
  volume  = {72},
  pages   = {1382--1384},
  year    = {1982}
}

@article{li2016,
  author  = {Li, T. and Senesi, A. J. and Lee, B.},
  title   = {Small angle {X}-ray scattering for nanoparticle research},
  journal = {Chem. Rev.},
  volume  = {116},
  pages   = {11128--11180},
  year    = {2016},
  doi     = {10.1021/acs.chemrev.5b00690}
}

@article{mittelbach1961,
  author  = {Mittelbach, P. and Porod, G.},
  title   = {X-ray low-angle scattering by dilute scattering colloidal systems. {T}he calculation of scattering curves of parallelepipeds},
  journal = {Acta Phys. Austriaca},
  volume  = {14},
  pages   = {185--211},
  year    = {1961},
  note    = {In German}
}

@article{rayleigh1881,
  author  = {{Lord Rayleigh}},
  title   = {On the electromagnetic theory of light},
  journal = {Philos. Mag.},
  volume  = {12},
  pages   = {81--101},
  year    = {1881},
  doi     = {10.1080/14786448108627074}
}

@article{wuttke2021,
  author  = {Wuttke, J.},
  title   = {Numerically stable form factor of any polygon and polyhedron},
  journal = {J. Appl. Crystallogr.},
  volume  = {54},
  pages   = {580--587},
  year    = {2021},
  doi     = {10.1107/S1600576721001710}
}

\end{document}